\documentclass[conference, 10pt]{IEEEtran}

\usepackage{cite}
\usepackage{url}
\usepackage{graphicx}
\usepackage{color}
\usepackage{placeins}
\usepackage{float}
\usepackage{tabularx,colortbl}

\usepackage[utf8]{inputenc}
\usepackage[T1]{fontenc}
\usepackage{amsmath,amssymb,bm}
\usepackage{booktabs,array}
\usepackage{xcolor}
\usepackage{tikz}
\newcommand{\gameurl}{https://sites.google.com/unicas.it/electromagnetic-information/machine-learning/playing-with-waves}
\usetikzlibrary{arrows.meta}
\graphicspath{{figures/}}
\definecolor{wblue}{HTML}{2A78D6}
\definecolor{worange}{HTML}{EB6834}

\newif\iflatexml\latexmlfalse
\IfFileExists{latexml.sty}{\usepackage{latexml}}{}

\iflatexml
\newcommand{\authorsize}{}
\newcommand{\qrbox}{50mm}
\newcommand{\titleshift}{}
\else
\newcommand{\authorsize}{\normalsize}
\newcommand{\titleshift}{\par\vspace{-4.27pt}}
\newcommand{\qrbox}{30mm}
\IEEEoverridecommandlockouts
\IEEEaftertitletext{\vspace{-16.163pt}}
\fi

\title{Can a Wave Guess Your Next Move? Rock--Paper--Scissors Between Humans and Electromagnetic Fields\titleshift}

\author{\IEEEauthorblockN{\authorsize Marco Donald Migliore}
\IEEEauthorblockA{DIEI, University of Cassino and Southern Lazio, Cassino, Italy (mdmiglio@unicas.it),\\
and EUt+ (European University of Technology), Cassino}}

\begin{document}

\maketitle

\begin{abstract}
An electromagnetic field carries information, and a structure that controls its configuration can also process it. We illustrate this idea with a game. A circular structure with twelve sources, three concentric reactive sheets and three receivers plays rock--paper--scissors against humans: the last two rounds select which sources are on, the sheets shape the field, and the receiver that collects the largest power gives the predicted next human move. The sheets are designed by minimizing a cross-entropy, i.e., by maximizing the information about the player that the structure uses, while favoring power efficiency and limiting the susceptances. During the match, only the outer sheet is adjusted, to follow the habits of the opponent. The structure is tested with a two-dimensional full-wave model on 58 recorded matches (116 players, 300 rounds each), always on players not used in the design. The information used is only 0.076~bit per round: humans are almost random, but not quite. The structure exploits this tiny amount of information to win 45.9\% of the rounds and lose only 26.7\%, against 33.3\% for random play.
\end{abstract}

\section{Introduction}

In rock--paper--scissors, two players simultaneously choose rock (R), paper (P) or scissors (S). Rock beats scissors, scissors beats paper, and paper beats rock; equal moves give a tie. The only equilibrium strategy is to play the three moves at random with probability $1/3$: a player who does so cannot be beaten on average, but cannot beat anyone either. An advantage exists only if the opponent has habits \emph{and} these are recognized.

\begin{figure}[!t]\centering
	\includegraphics[width=0.86\columnwidth]{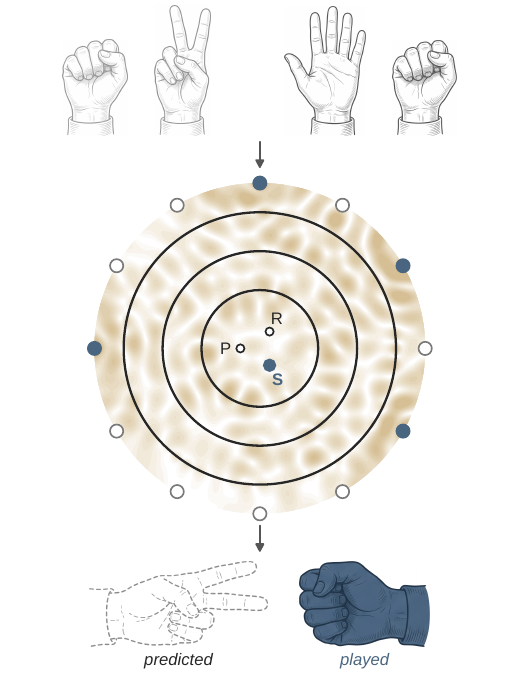}
	\caption{Playing rock--paper--scissors with waves. Top: the last two rounds, the most recent on the right; in each pair, the human's move is on the left and the machine's on the right. Middle: the two rounds switch on four of twelve sources (filled dots), and three concentric reactive sheets steer the field so that the receiver of the most likely next human move (R, P or S) collects the most power. Color shading: computed field amplitude (darker is stronger). Bottom: the machine plays the move that beats the prediction.}
	\label{fig:intro}
\end{figure}

Experimental psychology has shown that such habits exist \cite{dyson2016}: the next move of a human player depends, to a small but measurable extent, on what has just happened. Computer programs that exploit these habits win against humans \cite{wang2020}. In this paper, the opponent that tries to exploit this weakness is not a computer program but an electromagnetic field (Fig.~\ref{fig:intro}). The aim is to show, through a toy example, that wave-processing devices can address complex tasks even when the outcome is inherently uncertain. Among games, the closest precedent we found is the diffractive optical network of \cite{qiu2024}, which plays tic-tac-toe. That network selects the best move in a game with perfect information, whereas the electromagnetic structure proposed here anticipates what a person is about to do and adapts to that player during the match.

To understand how this is possible, it is useful to look at electromagnetics from the perspective of information, which is associated not with a single field, but with the set of configurations that can be distinguished on an observation surface in the presence of noise \cite{migliore2008}. Processing information with waves means transforming this set in a controlled way \cite{direnzo2023}.

Let $\bm\theta\in\Theta\subset\mathbb{R}^{M}$ collect the control parameters of a wave-processing structure, and let $\bm x$ be the input, encoded in the source excitations. The structure maps them onto a field $E(\bm r;\bm\theta,\bm x)$. For a given input, the set
\begin{equation}
	\mathcal{E}_{\bm x}=\{E(\cdot\,;\bm\theta,\bm x):\ \bm\theta\in\Theta\}
	\label{eq:family}
\end{equation}
is a family of fields controlled by $M$ parameters. Classical electromagnetic information theory (EIT) considers arbitrary currents of bounded norm, which generate an ellipsoid in field space whose significant axes are counted by the number of degrees of freedom (NDF) of the field \cite{migliore2008}. In parametric EIT \cite{migliore2026param}, the family is instead a curved set, described by its intrinsic dimension $d\le M$, i.e., the number of locally independent directions of variation, and by its metric volume, which sets how many fields can be distinguished at a given resolution.

The two arguments of $E$ have different roles: $\bm x$ carries the data of the moment, $\bm\theta$ what has been learned. \emph{Learning is a motion in the control space that deforms the set of fields} $\{E(\cdot\,;\bm\theta,\bm x)\}_{\bm x}$ \cite{migliore2026param} until inputs that require different predictions produce clearly distinguishable fields. Neural networks admit a similar picture: training chooses the transformations that progressively reshape the data manifolds, layer by layer, until they become separable \cite{cohen2020}. In this sense, hardware that controls the configuration of a field, and associates it with information, can play the role of a trained network.

\begin{figure}[!t]\centering
	\iflatexml
	\includegraphics[width=\columnwidth]{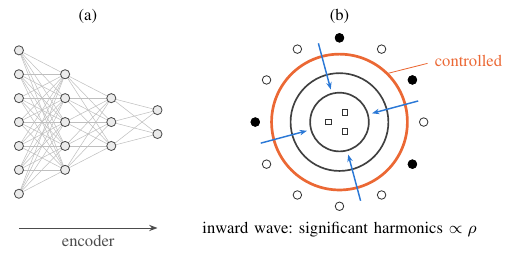}
	\else
	\begin{tikzpicture}[scale=0.92,every node/.style={font=\footnotesize}]
		\foreach \c/\na/\nb in {0/7/5,1/5/3,2/3/2}{\foreach \i in {1,...,\na}{\foreach \j in {1,...,\nb}{\draw[black!25,line width=0.25pt] ({0.85*\c},{0.44*(\i-(\na+1)/2)})--({0.85*(\c+1)},{0.44*(\j-(\nb+1)/2)});}}}
		\foreach \c/\n in {0/7,1/5,2/3,3/2}{\foreach \i in {1,...,\n}{\node[circle,draw=black!70,fill=black!8,inner sep=1.55pt] at ({0.85*\c},{0.44*(\i-(\n+1)/2)}) {};}}
		\draw[-{Stealth[length=4pt]},black!70] (0,-1.95)--(2.55,-1.95) node[midway,below]{encoder};
		\node at (1.27,1.95) {(a)};
		\begin{scope}[xshift=5.9cm]
			\draw[worange,line width=1.3pt] (0,0) circle (1.25);
			\draw[black!75,line width=0.8pt] (0,0) circle (0.9);
			\draw[black!75,line width=0.8pt] (0,0) circle (0.54);
			\foreach \i in {0,...,11}{\node[circle,draw=black!80,fill=white,inner sep=1.45pt] at ({30*\i}:1.55) {};}
			\foreach \i in {1,3,6,11}{\node[circle,draw=black,fill=black,inner sep=1.45pt] at ({30*\i}:1.55) {};}
			\foreach \i in {60,180,300}{\node[draw=black!80,fill=white,inner sep=1.35pt] at (\i:0.2) {};}
			\foreach \i in {15,105,195,285}{\draw[-{Stealth[length=3.5pt]},wblue,line width=0.7pt] (\i:1.5)--(\i:0.62);}
			\node[worange,anchor=west] at (1.62,1.12) {controlled};
			\draw[worange,line width=0.4pt] (1.62,1.08)--(45:1.27);
			\node at (0,1.95) {(b)};
			\node at (0,-1.98) {inward wave: significant harmonics $\propto\rho$};
		\end{scope}
	\end{tikzpicture}
	\fi
	\caption{(a) A network whose layers become narrower, as in an encoder. (b) The circular structure: the number of significant angular harmonics of the field decreases with the radius. Sources: circles (black: on); receivers: squares; the outer sheet (orange) is the one adjusted during the match. The similarity is geometrical.}
	\label{fig:funnel}
\end{figure}

The circular geometry strengthens the similarity (Fig.~\ref{fig:funnel}). The number of significant angular harmonics of the field on a circle of radius $\rho$, and hence the number of independent ways in which its shape can be controlled, is approximately proportional to $\rho$ \cite{migliore2008}. Moving inward, this number decreases, like the width of the layers in an encoder.

The mechanism is simple (Fig.~\ref{fig:intro}). The moves of both players in the last two rounds are encoded in twelve sources placed outside the outermost sheet: each of the four moves switches on one source out of three. The field propagates through the three sheets, which redistribute it, and reaches three receivers at the center, one for each possible next move of the human. The receiver that collects the largest power gives the predicted move, and the machine plays the one that beats it.

Note that the parallel with a standard neural network is only partial. In the structure considered here, the field is \emph{linear} in the excitations, and the only nonlinearity is the power detection at the receivers. Moreover, the sheets interact in both directions, so that the structure is not a simple feed-forward cascade.

\section{The Game as an Information Problem}\label{sec:game}

Loosely speaking, the structure shapes the field so that the little information contained in the past moves becomes a difference in power at the receivers.
To reach this goal, the structure uses as input the \emph{history} of the last two rounds, i.e., a binary vector $\bm x\in\{0,1\}^{12}$ made of four groups of three elements (R, P, S), one group for each move. In each group only the element of the move played is 1, so that four sources are on and there are $3^4=81$ histories. In the recorded matches the place of the machine is taken by the human opponent, and both players are predicted in turn.

Let $\bm X$ be the history and $Y$ the next human move, with values $\bm x$ and $y$. The powers $P_1,P_2,P_3$ at the three receivers, one per move, are read as probabilities,
\begin{equation}
	p(y|\bm x)=\frac{P_y(\bm x)}{P_1(\bm x)+P_2(\bm x)+P_3(\bm x)},
	\label{eq:p}
\end{equation}
and the machine plays the move that beats the most likely one. In this sense, the structure is a deterministic system that acts as a probabilistic classifier: the randomness is in the human, not in the wave. Let $q$ be the distribution observed in the data. The sheets are designed by minimizing the cross-entropy between the observed behavior and the prediction \cite{cover},
\begin{equation}
	\begin{aligned}
	H(q,p)&=-\sum_{\bm x,y}q(\bm x,y)\log_2 p(y|\bm x)\\
	&=\underbrace{H(Y|\bm X)}_{\text{the human}}+\underbrace{D(q\,\|\,p)}_{\text{the structure}} .
	\end{aligned}
	\label{eq:ce}
\end{equation}
The conditional entropy $H(Y|\bm X)$ is the unpredictability of the human, which no machine that knows only $\bm X$ can reduce. The Kullback--Leibler divergence $D(q\,\|\,p)\ge0$ is the penalty for an imperfect prediction, and is the only term that depends on the structure. Since the mutual information is $I(Y;\bm X)=H(Y)-H(Y|\bm X)$, it follows that \cite{poole2019}
\begin{equation}
	I(Y;\bm X)\;\ge\;H(Y)-H(q,p).
	\label{eq:bound}
\end{equation}
Since $H(Y)$ does not depend on the sheets, minimizing the cross-entropy maximizes the right side of \eqref{eq:bound}.

For fixed sheets, the field $E(\cdot\,;\bm\theta,\bm X)$, briefly $E$, depends only on $\bm X$, and the powers $\bm P=(P_1,P_2,P_3)$ depend only on $E$. By the data processing inequality \cite{cover},
\begin{equation}
	H(Y)-H(q,p)\le I(Y;\bm P)\le I(Y;E)\le I(Y;\bm X).
	\label{eq:dpi}
\end{equation}
We call the first term the \emph{information used}, in bits per round. Without noise, as in all the results of this paper, the 81 histories give 81 different sets of powers, and the last two inequalities are equalities: the field preserves all the information. The loss is in the first step, where the powers are read as probabilities by \eqref{eq:p}, and is equal to $D(q\,\|\,p)$. The role of the sheets is therefore not to preserve the information, but to make it readable: they control the interference among the sources so that, for each history, the power is divided among the three receivers as closely as possible to the actual probabilities of the next move.

We use the matches between humans collected by Brockbank and Vul at the University of California San Diego \cite{brockbank2020} and analyzed in \cite{brockbank2021}: 58 complete matches of 300 rounds each, played by 116 college students, for a total of 34\,378 rounds to be predicted.\footnote{\raggedright Data openly available at \url{https://github.com/erik-brockbank/rps-games-analysis}, commit \texttt{9f07e14}, file \texttt{data/rps\_v1\_data.csv} \cite{brockbank2021}.} The results are obtained by cross-validation on 10 groups, split by match.

The habits become visible when two consecutive moves of the same player are considered. A player who has just moved one step ``up'' in the cycle R$\to$P$\to$S$\to$R, e.g., from R to P, takes another step up, to S, in 47\% of the cases; after a step ``down'', the next step is again down in 45\%. A random player would do so in 33\% of the cases. The information that these habits provide is, however, very small: a table of the move frequencies after each of the 81 possible two-round histories, evaluated by \eqref{eq:bound} on players not used to build it, gives $I(Y;\bm X)\gtrsim 0.06$~bit per round, out of a maximum of $\log_2 3\simeq 1.585$~bit.

\section{The Wave Processor}\label{sec:structure}

The processor is a two-dimensional circular structure (Fig.~\ref{fig:intro}). Twelve line sources, one per input, lie on a circle of radius $4.25\lambda$, and three receivers, one per move, on a circle of radius $0.5\lambda$; each receiver is loaded with a reactance, designed together with the sheets. Between the sources and the receivers there are three concentric, lossless reactive sheets, of radii $1.5\lambda$, $2.5\lambda$ and $3.5\lambda$, with normalized susceptance
\begin{equation}
	B_l(\varphi)=b_{l}+\sum_{s=1}^{Q_l}\left(a_{ls}\cos s\varphi+c_{ls}\sin s\varphi\right),\quad l=1,2,3,
	\label{eq:B}
\end{equation}
where $Q_l=8,10,12$ from the inner to the outer sheet, and $|B_l|\le4$. This very flexible geometry is based on a circular version (C-SIM) of the stacked intelligent metasurface (SIM) architecture \cite{an2023,an2025,migliore2027class}, and combines two ideas: the use of controlled elements arranged in concentric circles around the antenna \cite{migliore2005parasitic}, and the processing of the wave before it reaches multiple receiving elements, introduced in the adaptive MIMO antenna (ADAM) \cite{migliore2006adam}. Here, the discrete elements loaded by PIN diodes are replaced by metasurfaces, which allow a much finer control of the field along the whole circle. Related wave-domain processors include dynamic scattering arrays, in which reconfigurable passive scatterers surround a few active antennas \cite{dardari2026dsa}, and stacked metasurfaces used for over-the-air binary classification \cite{stylianopoulos2026elm}. Unlike in diffractive neural networks \cite{lin2018}, made of planar layers whose mutual reflections are neglected, here the sheets are concentric, and the reflections between them are fully included and exploited in the design.

The structure is analyzed by expanding the field in cylindrical waves \cite{harrington}, including all the reflections between the sheets. The result is the transfer matrix $\mathbf T(\bm\theta)\in\mathbb C^{3\times12}$ from the sources to the receivers, which gives the powers
\begin{equation}
	P_y(\bm x)\propto\Big|\sum_{n=1}^{12}T_{yn}(\bm\theta)\,x_n\Big|^2 .
	\label{eq:power}
\end{equation}
The fields of the four active sources add coherently at the receivers: by controlling their amplitudes and phases, the sheets decide which receiver collects the largest power. Only the power is measured, so that no phase information is needed.

The sheets are first designed on the average player, by minimizing \eqref{eq:ce} with a mild reward for the efficiency, i.e., the fraction of the delivered power that reaches the receivers, and a penalty on $|B_l|>4$. The cost is averaged over small random errors of the sheets and small frequency shifts, to obtain a robust design. The resulting efficiency is 1.9\% on average.

During the match only the outer sheet, the most accessible one, is adapted to the player, so that $\bm\theta\in\mathbb R^{25}$ collects its coefficients. After round $t$ the function to be minimized is
\begin{equation}
	C_t(\bm\theta)=\frac{\kappa\,H_{\rm pop}(\bm\theta)-\sum_{i\le t}\gamma^{\,t-i}\ln p(y_i|\bm x_i;\bm\theta)}{\kappa+\sum_{i\le t}\gamma^{\,t-i}},
	\label{eq:adapt}
\end{equation}
where $\bm x_i$ and $y_i$ are the history and the move of round $i$, and $H_{\rm pop}$ is the cross-entropy, with natural logarithm, on the matches used for the design. The constant $\kappa$ ($100$ or $200$) weighs the average player against the individual one, and $\gamma=0.99$ slowly forgets old rounds. One step is made per round,
\begin{equation}
	\bm\theta_{t+1}=\bm\theta_t-\big(\mathbf F+\epsilon\mathbf I\big)^{-1}\nabla C_t(\bm\theta_t),
	\label{eq:step}
\end{equation}
where $\mathbf F$ is the Fisher information matrix of $p(y|\bm x;\bm\theta)$, averaged over the 81 histories, each weighted by its frequency in the matches used for the design, and computed once, for the initial sheets, and $\epsilon$ is a small regularization; the change of $B_3$ in one round is limited to 0.3. This is a regularized natural-gradient step \cite{amari1998}. In the language of parametric EIT \cite{migliore2026param}, $\mathbf F$ is the metric in which a step in the control space is measured.

\section{Results}\label{sec:results}

The 58 matches are divided into ten groups. The players of each group are predicted by a structure designed only on the other nine groups, so that neither the player nor the opponent has been seen before. The constants $\kappa$ and $\gamma$ are also chosen without using the players of the group, on an ideal model in which $\mathbf T$ in \eqref{eq:power} is replaced by free complex weights. Every prediction uses only the past rounds.

The entropy of the next move is $H(Y)=1.584$~bit, practically the maximum $\log_23\simeq1.585$~bit, which confirms how difficult the task is. The information used is 0.041~bit per round with fixed sheets, i.e., knowing only the habits of the average player, and almost doubles, to 0.076~bit, when the outer sheet is adapted to the opponent. This exceeds the 0.06~bit of the frequency table because the adaptive sheet also learns from the previous rounds of the individual player, but it is still only about 5\% of $H(Y)$.

This small amount of information is enough to win. A player who chooses at random wins 33.3\% of the rounds. With fixed sheets the structure already wins 42.6\%, and with the adaptive one 45.9\%, while only 26.7\% of the rounds are lost. The advantage in a single round is small, but it accumulates: at the end of a 300-round match, the structure is ahead by 57 rounds on average, and it finishes ahead of 97\% of the 116 players, against 87\% with fixed sheets.

To identify how much information is lost because of the constraints of a physical structure, as a reference we consider an ideal structure, in which $\mathbf T$ in \eqref{eq:power} is replaced by free complex weights. After adaptation it uses 0.102~bit per round and wins 47.4\% of the rounds. The electromagnetic structure, when all three sheets and the receiver reactances are adapted (66 parameters), uses 0.091~bit and wins 46.9\%. The outer sheet alone, with 25 parameters, still uses 0.076~bit, about three quarters of the ideal value, and wins 45.9\%. Hence, most of the information that an ideal structure can use is still available when the field is controlled by a few passive sheets.

\begin{figure}[!t]\centering
	\includegraphics[width=\columnwidth]{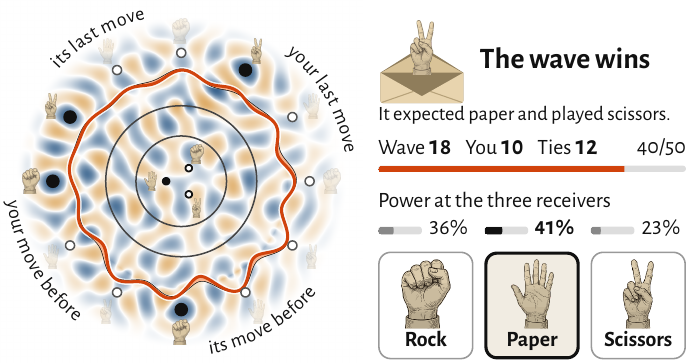}\\[3mm]
	\begin{minipage}[c]{\qrbox}\centering
		\includegraphics[height=28mm]{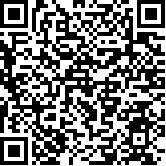}
	\end{minipage}\hspace{4mm}%
	\begin{minipage}[c]{45mm}\raggedright\sffamily
		{\large\bfseries Play against the wave}\\[1.5mm]
		{\small Scan the code: the game runs in the browser of a phone or a computer.}
	\end{minipage}
	\caption{Interactive version of the game after 40 rounds against a simulated player with average habits (colors adapted for print). Left: instantaneous field (blue and sand: opposite signs); black dots: sources on. The orange line plots the susceptance of the outer sheet around the circle, the thin black line its initial value. Right: the paper receiver collects the most power, so the wave plays scissors. The QR code opens the game.}
	\label{fig:game}
\end{figure}

\section{Conclusion}

Although deliberately simple, this example shows the potential of wave processing. The same physical structure stores what has been learned from a population, combines the events of the recent past through interference, and is specialized to a single individual by acting on a small number of parameters. These are the basic ingredients of a predictive system, and here they are obtained by controlling the configuration of a field, even in a problem in which the outcome is almost random.

The correction of the outer sheet is computed by a digital processor, and the recorded players do not react to the machine.

Readers can play against the simulated structure in an interactive version (Fig.~\ref{fig:game}), which runs entirely in the browser and neither records nor transmits any data: \expandafter\url\expandafter{\gameurl}.

\section*{Acknowledgment}
The author thanks E.~Brockbank and E.~Vul for making their data available. Claude was used to assist with manuscript preparation and numerical implementation. The hands in Fig.~\ref{fig:intro} were generated with Gemini (Google). All AI-assisted content was reviewed and verified by the author, who takes full responsibility for the accuracy and conclusions of this work.

\end{document}